# Good Enough Decisions Over Optimal Software Release Planning Decisions in Digital Health

Elmira Onagh[a], Dennis Johnson[a], Matthieu Vautrin[b], Alireza Davoodi[c] and Maleknaz Nayebi[a]

[a]*York University,*
[b]*JUNIA ISEN Lille,*
[c]*Curatio,*

ABSTRACT

COVID-19 accelerated the digital-health market, resetting user expectations at a pace that makes traditional release planning brittle. In partnership with Curatio, we conducted a 12-month longitudinal case study to evaluate and improve the release process for their flagship app, STRONGER TOGETHER. First, we mined public app store data to map the product space and quantify the reuse value of 134 candidate features. Next, we formulated a bi-objective optimization that maximizes reuse value while preserving feature cohesion, yielding a data-driven “Plan K” for the next release. Finally, we compared this plan with the two releases Curatio shipped, combining artifact analysis with semi-structured interviews. Five of the seven recommended features were adopted, capturing 80% of the predicted reuse value; two high-impact items were deferred because of technical and regulatory constraints. The evaluation identifies four recurrent “release traps" that explain why theoretically optimal plans can fail in practice and demonstrates how good-enough, continuously replanned roadmaps can deliver most of the benefits with significantly less risk. The study contributes a replicable appraisal method for feature-reuse decisions and offers actionable guidance for industrial teams facing the same balance of legacy maintenance, rapid innovation, and market uncertainty.

## 1. Introduction

The digital-health market remains fragmented and fiercely competitive, forcing vendors to meet two simultaneous release-planning constraints: (i) deliver baseline capabilities such as secure data handling and HIPAA compliance[1] that regulators and payers now regard as non-negotiable, and (ii) introduce differentiating features fast enough to retain users across moral, social, economic, physical, and mental-health dimensions (1; 2; 3). In practice, that balance is attainable only through systematic software reuse, specifically via open-source libraries, proprietary frameworks, and modular services. This approach not only reduces costs but also frees up resources to drive genuine innovation.(4; 5). Release managers increasingly mine app-store data to benchmark competitors, trace feature-adoption curves, and strategically time their own releases (6). These data-driven tactics thrive in multi-sided platform markets, where value flows among developers, platform owners, and end-users. Understanding these value flows has become integral for effectively positioning and pricing new releases (7; 8; 9; 10; 11; 12).

One proven route to accelerated, reliable delivery of new releases is feature reuse for repurposing tested software capabilities, then adapting them to new contexts (13; 14). In parallel, modern software evolution has become decisively data-driven. Readily available user feedback, social-media signals, and large-scale analytics now play a crucial role in shaping requirements engineering and guiding release decisions (15; 16; 17). Reuse and data-driven planning reinforce each other. Reuse reduces cost and risk, while analytics reveal which features are most likely to deliver the greatest user and business values (5; 18).

In the longitudinal case study that motivates this work, our industry partner approached us with a recurring release planning challenge. Over multiple product cycles, their teams were required to decide how to balance two competing pressures: reusing existing, proven capabilities to satisfy regulatory, architectural, and resource constraints, while simultaneously introducing sufficiently novel and cohesive features to maintain product differentiation in a crowded and highly regulated digital health market. Although prior work recognizes the benefits of reuse and data-driven planning, it provides limited guidance on how such trade-offs can be systematically supported across successive releases in a real-world industrial setting. As with other industry case studies (19), the intent of this work is not to claim statistical generality, but to provide grounded insights into release planning practices under real-world constraints.

In this context, we undertook a co-design and co-creative process with Curatio, a Canadian health software firm whose flagship app, STRONGER TOGETHER, delivers privacy-compliant peer support in 15 languages and over 100 countries. Curatio operates at the intersection of strict regulatory compliance and competitive digital-health markets, where reuse and innovation must be carefully balanced during release planning. Its rapid release cycle, reliance on modular services, and willingness to provide longitudinal access to planning and implementation data made it a suitable setting for examining reuse-oriented, data-driven release decisions

eonagh@yorku.ca (E. Onagh); denj@yorku.ca (D. Johnson); matthieu.vautrin@student.junia.com (M. Vautrin); alireza@curatio.me (A. Davoodi); nayebi@yorku.ca (M. Nayebi)
ORCID(s):

[1] Health Insurance Portability and Accountability Act (U.S.)

in practice. Through our collaboration, we mined app-store metadata, reviews, and feature descriptions to identify reusable, high-value services and schedule their introduction across successive release cycles; thereby strengthening Curatio’s competitive edge while preserving cost discipline and ensuring regulatory compliance. With Curatio, we set out to test the synergy between feature reuse and data-driven planning in practice. Guided by the company’s strategic objectives, we formulated three research questions:

**RQ1 (Positioning). How distinctive are STRONGER TOGETHER’s features within the digital-health ecosystem?**

For this purpose, we identified applications in the digital-health domain in the Google Play Store, and for each application, we extracted features from the app descriptions. We validated these features against Curatio’s internal catalog and compared them with peer apps to assess differentiation.

**RQ2 (Planning). Which set of candidate features should be prioritized in the next release to maximize user value and reuse potential?**

We framed the decision to add a feature to the next release cycle as a bi-objective linear optimization problem, combining expert judgments on feature cohesion with capacity constraints. We define *feature reuse* as the frequency of a feature appearing in similar apps and use it as a proxy for the baseline capabilities users expect. This allows the bi-objective optimization to balance the introduction of novel, high-value features with the retention of expected features.

**RQ3 (Adoption). Which of the recommended features were ultimately delivered by the company, and what factors led to the deferral of the others?**

Twelve months after delivering the optimized release plan to the development team, we compared it with the implemented releases and, through interviews with the team, identified organizational and market constraints that hindered adoption.

Answering these questions resulted in a release plan that balanced *value maximization* with product *coherence*. Yet, our twelve-month follow-up revealed four **planning traps** that can derail an otherwise well-optimized roadmap once it encounters industrial realities. Because many contextual factors remain unmodeled, search-based optimizers often deliver solutions that are simply too perfect to execute. In Curatio’s case, a deliberately good-enough plan proved more resilient. Recognizing and sidestepping these traps is critical for any firm that relies on reuse and data analytics to stay ahead in fast-moving, multi-sided markets.

Optimized release planning models are well known to encounter limitations in practice (20), often because they must operate under incomplete information and evolving constraints. In our longitudinal study with Curatio, deviations from the optimized plan were not solely attributable to unknown internal variables, but also to the dynamics of the surrounding ecosystem. As peer applications evolved, succeeded, or failed, their trajectories compounded over time, influencing reuse signals, user expectations, and perceived value. These compound ecosystem effects are difficult to anticipate at planning time, yet they represent an important source of uncertainty that future work can further model and test.

This study also serves as a real-world evaluation of established release planning methodology, particularly the reuse-oriented optimization framework proposed by Nayebi and Ruhe (21) for designing super mobile applications. Our findings show that, with appropriate contextual adjustments to priorities, cohesion, and constraints, the core ideas of this framework remain viable in an industrial digital health setting. This provides empirical evidence that such methods can move beyond controlled or synthetic settings and meaningfully support real product decisions.

Although grounded in a digital health domain, the methods used in this work, including mining publicly available app store data, extracting reusable feature sets, and supporting release planning through reuse-oriented optimization, form a reusable template for software teams in both open source and commercial contexts. Projects with limited resources, volunteer contributors, or strict architectural and regulatory constraints face similar challenges in deciding which capabilities to reuse, prioritize, or defer. The twelve-month follow-up further revealed four release planning traps that can derail even well-optimized roadmaps once they encounter organizational and market realities. While identified in a single company, these traps reflect structural challenges common across software ecosystems, making the practices and heuristics derived here broadly applicable to practitioners who rely on reuse and data-driven planning in fast-moving environments.

The remainder of this paper is organized as follows. Section 2 introduces the problem statement and describes the methodology employed in this study. Section 3 provides an overview of the dataset used for the analysis. The results of our empirical investigation are presented in Section 4, followed by a discussion of the study’s limitations in Section 5. Related work is reviewed in Section 6. We conclude the paper with a broader discussion in Section 7 and final remarks in Section 8.

## 2. Problem Scope and Research Method

We conducted a *longitudinal action-research case study* across twelve months with Curatio’s product team. The goal was to keep STRONGER TOGETHER competitive after its rapid, COVID-era launch by adding high-value features while reusing proven, HIPAA-compliant components drawn from peer apps. The resulting release plan had to balance *value maximization* with *product coherence* and remain executable under real-world constraints. Figure 1 shows the study timeline, divided into three phases. Blue bars indicate periods of active researcher involvement; green bars mark Curatio’s independent development work. The three phases of the study are used to answer the three research questions:

1. **Baseline assessment (RQ1).** We benchmarked STRONGER TOGETHER against functionally similar apps, validating

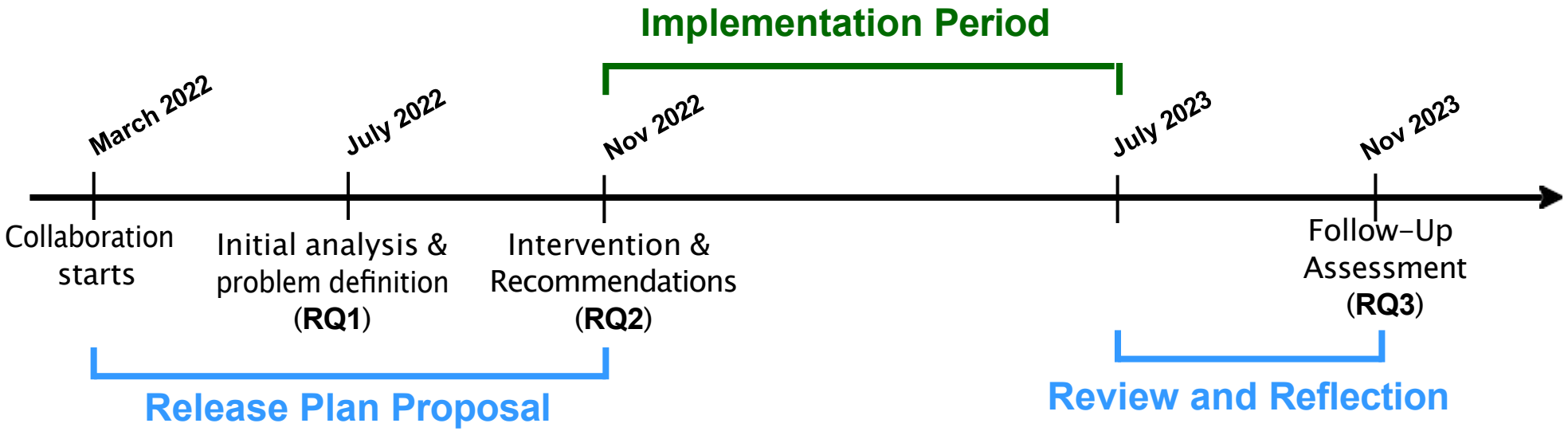

**Figure 1:** Timeline of the longitudinal study over twelve months. The longitudinal study is divided into three phases: the release plan proposal, the implementation period, and the review and reflection period. The blue shows the period in which the research team was involved (phases one and three), while the green indicates independent production by Curatio (phase two).

extracted features with Curatio's Catalog to identify differentiation and reuse opportunities.

2. **Intervention & release-plan proposal (RQ2).** Using Nayebi and Ruhe's data-driven optimizer for the Next-Release Problem (21), extended to our ecosystem model (22), we generated alternative plans that maximize user value and feature cohesion under capacity limits. The plans were negotiated with the product team.

3. **Follow-up assessment (RQ3).** After one major release and several maintenance patches, we compared the shipped features with the recommended plan, interviewed the team, and documented four *planning traps*, practical barriers that led Curatio to adopt a deliberately *good-enough* roadmap instead of the optimizer's “perfect” solution.

## 2.1. Context and Baseline Analysis: Status Quo in the Marketplace (RQ1)

Understanding a feature's *value* is inherently context-dependent. Khurum et al. (23) frame value in a software-value map; yet, the benefit of any given feature still relies on user expectations and the competitive landscape. In practice, as stated by models like Kano (3), a sustainable product must couple its *differentiation value*, the novel functionality that sets it apart, with the *baseline capabilities* users already assume will be present. A reliable way to discover those baseline capabilities is to mine and *reuse* features that comparable apps already expose (13; 14). Therefore, as a first step to understanding the market's current status, we extract features from peer apps.

*Feature extraction.* For this purpose, we adopted the method of Harman et al. (24), widely used for deriving features from app-store descriptions (25). After standard pre-processing (stop-word removal, lemmatization, elimination of non-English tokens), we applied `NLTK`'s `CollocationFinder` to harvest frequent bi-grams and tri-grams (i.e., *featurelets*). Then, we applied a greedy hierarchical clustering algorithm and grouped related featurelets into distinct *features* (henceforth, the terms “features” and “functionalities” will be used interchangeably).

*Similarity and difference metrics.* For STRONGER TOGETHER and every peer app identified in Section 3, we computed:

- *Similarity degree*: The count of features shared with STRONGER TOGETHER.

- *Difference degree*: The count of features present in the peer app but absent from STRONGER TOGETHER.

These two measures allow us to (i) characterize the app's core feature set, (ii) highlight unique differentiators, (iii) gauge its competitive posture, and (iv) flag high-leverage candidate features for reuse in future releases.

## 2.2. Intervention & Recommendation: Value-Cohesive Release Planning (RQ2)

For STRONGER TOGETHER to remain attractive, it must deliver the *baseline value propositions* common in competing digital-health apps *while* adding new, coherent differentiators. To decide which peer apps belong in STRONGER TOGETHER's competitive “ecosystem”, we used the category labels that Google Play and the Apple App Store assign to listings (e.g., *Health & Fitness*, *Medical*, *Social Networking*). These store categories work as practical boundaries for defining a market segment (26). Any app that shared at least one category with STRONGER TOGETHER and focused on chronic-care self-management was considered a peer.

By analyzing these peers, we learned which features are already widely adopted; hence, they are expected by users. Reusing such “baseline” features maximizes immediate user value, but only if each new feature also fits the app's existing concept and roadmap. We therefore cast the release-planning task as a bi-objective optimization:

**Objective 1. Reuse value.** A feature's *reuse value*, also known as $value(f)$, is proportional to its frequency across peer apps. The more often a feature appears in the ecosystem, the stronger its baseline appeal to STRONGER TOGETHER's users. We sum $value(f)$ over the candidate feature set to model total user value, following linear formulations common in release-planning research (27; 28

**Objective 2. Cohesion value.** A feature must also fit the current product concept. Domain experts scored each candidate on *relevance* and *importance*; their product yields a *cohesion score*, denoted as $cohesion(f)$. Maximizing $\sum cohesion(f)$ safeguards product coherence while new capabilities are introduced.

The bi-objective optimization thus seeks a feature subset that (i) captures high reuse value and (ii) integrates smoothly with STRONGER TOGETHER's existing feature set. Nayebi and Ruhe (21) demonstrated that “super-apps” can be planned by harvesting high-value features from peer products and fusing them with the target app's existing set. Their optimization framework applies to both brown-field (next-release) and green-field (new-product) scenarios. We reuse this framework for STRONGER TOGETHER, but tune the priority weights, reuse value, feature cohesion, and regulatory fit to Curatio's specific business goals and technical constraints.

### 2.2.1. Feature Reuse Value

We estimate a feature's *reuse value* by counting how often it appears in peer apps. The rationale draws on prospect theory (29), and the Kano model (3; 30): users regard missing “expected” features as a loss, and losses weigh more heavily than equivalent gains. As pandemic urgency fades, Curatio wants STRONGER TOGETHER to retain its innovative, privacy-compliant peer-support edge while still delivering the baseline capabilities users now take for granted in digital-health apps. Consequently, feature frequency in the ecosystem serves as a direct proxy for reuse value. Hence, for each feature $f(n)$, we defined the $value(n)$ as the number of times the feature was reused by other apps:

$$value(n) = \left|\{\text{ peer app } | \ f(n) \text{ is present }\}\right| \tag{1}$$

A higher count signals a feature that users already expect and whose absence would likely be perceived as a loss.

### 2.2.2. Feature Cohesion Value

Not every widely used feature suits STRONGER TOGETHER; the app must remain conceptually consistent. We therefore assign each reuse candidate a *cohesion score* that combines (i) how well the feature fits the current product (*relevance*) and (ii) how important the originating app is in Curatio's target market (*importance*).

*Relevance.* Let $F = \{f(1), \ldots, f(N_1)\}$ be the features already implemented in STRONGER TOGETHER. Expert opinions are traditionally used in requirements prioritization and release planning (27; 30). Following this practice, we employed the judgments of domain experts to assess the cohesiveness of each candidate feature with the current version of STRONGER TOGETHER, using a nine-point scale commonly applied in such contexts (31). Two domain experts independently rated the fit of each candidate feature $f(n)$ on a 1–9 scale, as established in prior work (27; 31), where a score of 9 indicates that the feature integrates seamlessly with the existing set $F$, and a score of 1 signifies no fit.

*App importance.* Because Curatio competes in the *Health & Fitness* segment, features coming from apps in that category carry more strategic weight. For each peer app denoted as $app(p)$, we set:

$$importance(p) = \begin{cases} 1 + \eta, & \text{if } app(p) \in \text{“Health \& Fitness”}, \\ 1, & \text{otherwise,} \end{cases} \tag{2}$$

where $\eta > 0$ is a constant that reflects Curatio's market focus (32).

*Feature importance.* A feature may appear in several peer apps. Its overall importance is calculated as the mean of its importance scores across those apps:

$$importance(n) = \frac{1}{p} \sum_{i=1}^{p} importance(i), \tag{3}$$

where $p$ is the number of apps offering $f(n)$.

*Cohesion value.* Finally, the cohesion of a candidate feature is the product of expert relevance and market importance:

$$\text{cohesion}(n) = \text{relevance}(n) \times \text{importance}(n). \tag{4}$$

This metric allows us to favour features that both align with STRONGER TOGETHER's existing scope and originate from strategically significant apps.

### 2.2.3. Effort Identification

Effort estimation in software projects typically blends formal models with expert judgment (33). For each candidate feature, two Curatio domain experts provided person-hour estimates, and we calculated the average effort to be used in our model. Although expert estimates cannot capture every contingency, they supply a practical baseline for analyzing the effort associated with STRONGER TOGETHER's planned enhancements.

### 2.2.4. Objective Functions

We model the next-release decision as an $N$-dimensional Boolean vector $x$, where:

$$x(n) = \begin{cases} 1 & \text{if feature } f(n) \text{ is offered,} \\ 0 & \text{otherwise.} \end{cases} \tag{5}$$

*Objective 1: Reuse value.* Using the individual reuse value denoted as $value(n)$ from Eq. (1), we maximize the total reuse value of the new features:

$$C_1(x) = \sum_{n=N_1+1}^{N} value(n)\, x(n). \tag{6}$$

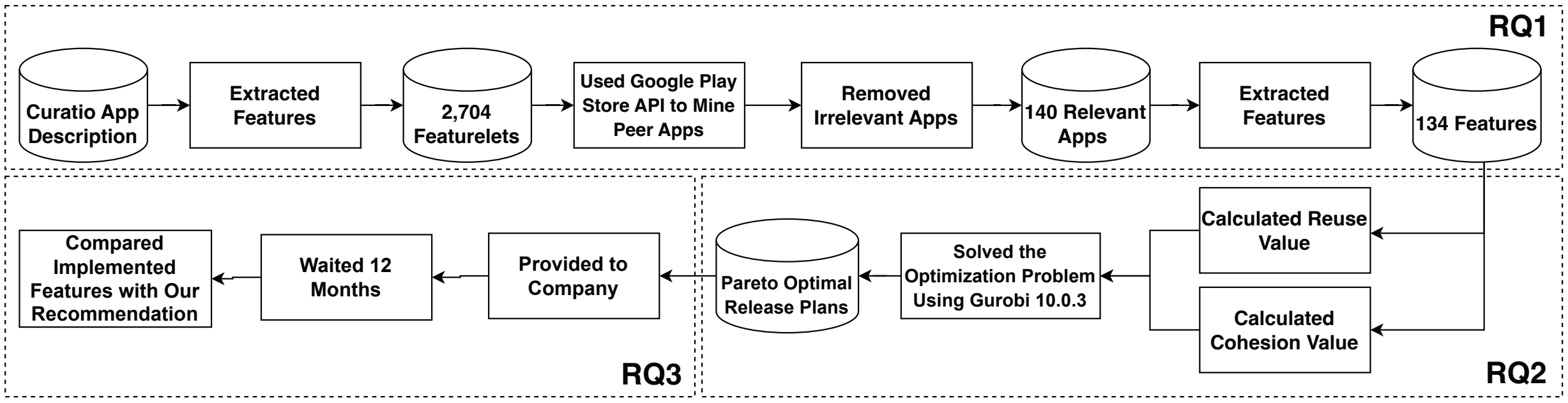

**Figure 2:** Overview of the methodology used in this study. First, we extracted Curatio's features from its app description and used them to mine peer applications and their features from the Google Play Store (RQ1). Next, we computed reuse and cohesion values for each of the 134 features and solved the optimization problem defined in Equation 9 to obtain Pareto-optimal solutions (RQ2). Finally, we shared these solutions with the company and, after a period of development, compared the implemented features with our recommended plans (RQ3).

*Objective 2: Cohesion.* With cohesion scores denoted as $cohesion(n)$ from Eq. (4), we simultaneously maximize the conceptual fit of the chosen features:

$$C_2(x) = \sum_{n=N_1+1}^{N} cohesion(n)\, x(n). \tag{7}$$

*Capacity constraint.* Additionally, the total engineering effort must not exceed Curatio's capacity:

$$\sum_{n=N_1+1}^{N} effort(n)\, x(n) \;\leq\; Capacity. \tag{8}$$

*Bi-objective optimization.* Because $C_1$ and $C_2$ are competing objectives, we search for Pareto-optimal solutions. Following Nayebi and Ruhe (21), we scalarize the problem:

$$G(\gamma, x) = \gamma\, C_1(x) + (1 - \gamma)\, C_2(x), \quad 0 < \gamma < 1. \tag{9}$$

Solutions from the parametric single-objective problem Equation (9), with the range of $\gamma$ varying between $(0, 1)$, represent trade-offs between feature cohesion and value. We formulated and solved this optimization problem using `Gurobi 10.0.3`, a tool widely used in both academic research and industry for complex optimization problems.

### 2.3. Follow-Up Assessment: Implemented vs. Recommended Releases (RQ3)

The optimized plans produced in **RQ2**, designed to balance feature value and product cohesion, were shared with Curatio's team alongside implementation road maps. Twelve months later, after one major public release, we compared the *implemented* feature set with the *recommended* plan. Our analysis drew on (i) official release notes and version logs, (ii) app-store metadata (feature lists, screenshots, changelogs), and (iii) semi-structured interviews with six team members (product owner, engineering lead, UX designer, and three developers) to distill outcomes, user feedback, and lessons learned.

Release planning proved to be a *wicked problem*: several proposals were over-optimized and could not be executed within real-world constraints, echoing the gap often observed between theoretical models and practice (7). The experience reinforced the need for iterative, adaptive planning cycles that accommodate shifting user needs and technical realities. We conducted a feature-level gap analysis, comparing the market-shipped releases with the model-recommended ones. The discrepancies highlight practical limitations and point to adjustments that will inform Curatio's future release strategies.

## 3. Empirical Data Collection and Analysis

This section details our data collection process for **RQ1** and the configuration of the bi-objective optimization for **RQ2**, grounding each step in the most relevant prior work. Figure 2 depicts an overview of our methodology, while Table 1 contains a summary of the data sources and their usage in our study.

### 3.1. Feature Distinction and App Composition (RQ1)

Following state-of-the-art description mining by Harman et al. (24; 25), we first pre-processed the STRONGER TOGETHER store description by removing stop-words and non-English terms, lemmatizing the remaining tokens, and extracting bi-grams and tri-grams to create *featurelets*. Agglomerative clustering then grouped related featurelets into candidate features.

*Peer-app discovery.* Each featurelet (and every logical AND combination of them) became a search query against the Google Play API. For the tri-grams *fact-based community*, *program community positive*, and *private community programs*, for instance, we issued seven queries: the three individual tri-grams plus the four possible multi-tri-gram combinations. In total, 991 queries were generated. A custom `Python` script retrieved the top 15 results per query and recursively downloaded full descriptions, resulting in 1,069 unique apps.

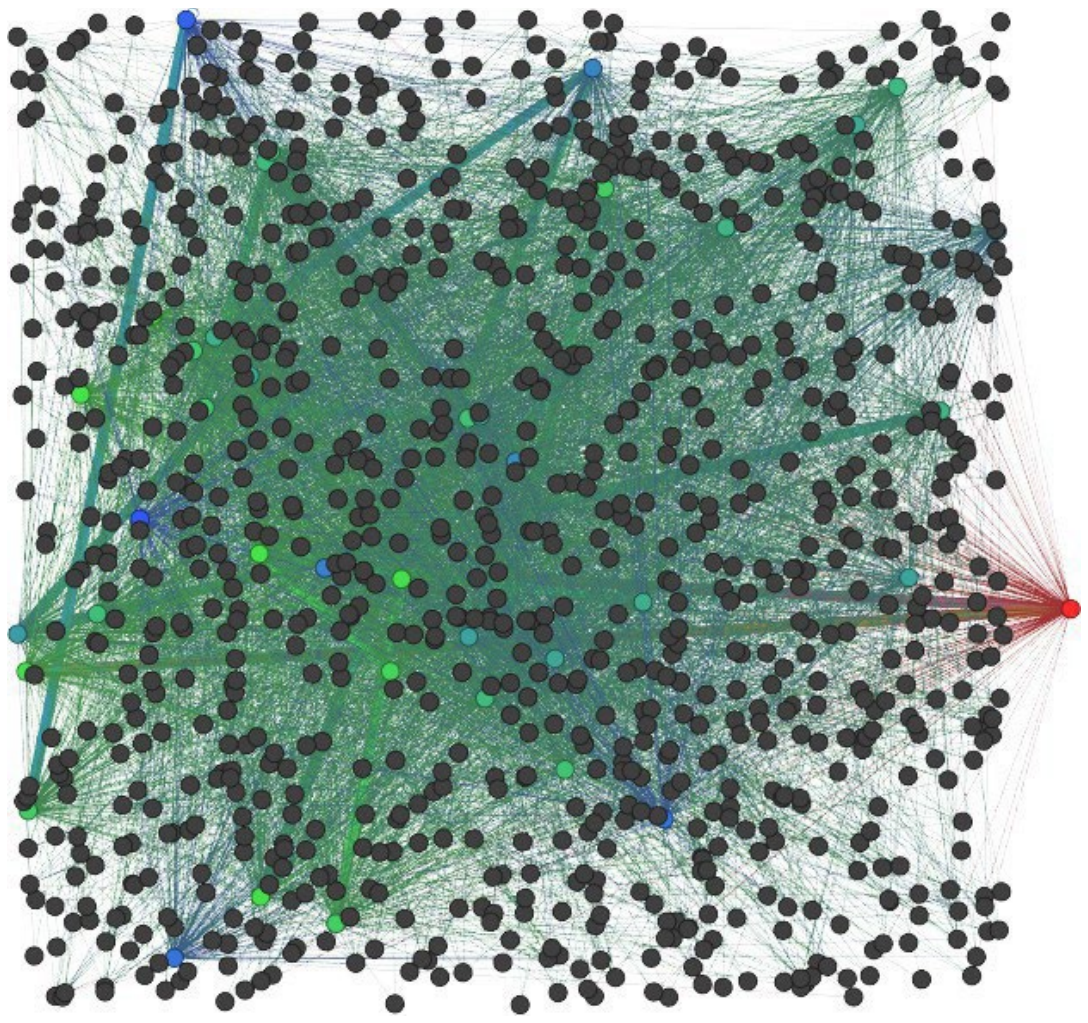

**Figure 3:** Market positioning of Stronger Together in the digital health sector. Green dots represent functionally similar peer apps, blue dots indicate functionally different apps, and the red dot marks Stronger Together.

*Feature extraction for peer apps.* We repeated the Harman et al. (24) pipeline on each peer-app description to extract features: (i) cleaning and lemmatization; (ii) bi/tri-gram extraction with NLTK’s `CollocationFinder` (34); (iii) greedy hierarchical clustering to obtain higher-level features. This approach captures both semantic commonalities and wording variations across descriptions.

*Similarity and difference metrics.* For every peer app, we computed its *similarity degree* (number of features shared with STRONGER TOGETHER) and *difference degree* (features present only in the peer). Ranking apps on these two metrics revealed (i) direct competitors with many overlapping functions and (ii) niche apps sharing only a limited subset of features, information that Curatio can use to position STRONGER TOGETHER. Detailed results appear in Section 4.

## 1.1. Optimized Modeling of Next Release for STRONGER TOGETHER(RQ2)

Following the extraction of features from 1,069 peer apps, we evaluated each candidate’s *reuse value* and *cohesion* according to Eqs.(1) and(4).

*Reuse value.* For every feature, we checked whether its representative bi/tri-grams (*featurelets* (25)) occurred in each app description. The frequency of occurrence across the 1,069 apps is the $value(ee)$ term in Eq. (1).

*Cohesion.* Two domain experts rated the *relevance* of every candidate feature $ff(ee)$ to the current STRONGER TOGETHER roadmap on a 1–9 Likert scale (1 = no fit, 9 = perfect fit). Apps were then classified into *Health & Fitness* (the same category as STRONGER TOGETHER) versus *Other*. Using $\eta\eta = 1$ in Eq. (2), a feature appearing in a *Health & Fitness* app is deemed twice as important as one found only in other categories. Averaging these app-level scores via Eq. (3) yields $importance(ee)$. Cohesion is then $cohesion(ee) = relevance(ee) \times importance(ee)$.

*Ranking and optimization.* Features were ranked by cohesion to give Curatio an intuitive shortlist. We then populated the objective functions in Eqs. (6) and (7) with the calculated $value(ee)$ and $cohesion(ee)$ scores and solved the resulting bi-objective problem with the `Gurobi 10.0.3` optimizer (via its `MATLAB` interface). Figure 3 visualizes the functional landscape: green nodes represent apps with high overlap, blue nodes highlight functional gaps, and the red node is STRONGER TOGETHER itself.

## 1.2. Longitudinal Analysis and Lessons Learned (RQ3)

In **RQ3**, we examined the gap between the optimizer’s recommended release plan and the features Curatio actually shipped after one year. Our empirical protocol combines quantitative trace data with qualitative insights, allowing methodological triangulation.

*Time frame and releases.* We waited twelve months to give the team time for one major release (v2.0) and its subsequent maintenance patches (v2.0.x–v2.2). This window was long enough for meaningful user uptake yet short enough to preserve recall accuracy in retrospective interviews.

We triangulated three complementary data streams. First, we parsed official release artifacts such as release notes, version-control tags, and internal change logs to compile the definitive list of features actually shipped. Second, we consulted public app-store metadata (feature bullets, screenshots, and “What’s New” text) to externally verify each released capability. Discussions linked to the release branch. Finally, we conducted semi-structured interviews (45–60 minutes each) with six key team members, the product owner, engineering lead, UX designer, and three developers. The interview guide probed their rationale for accepting or discarding our recommendations, unforeseen constraints, and views on the optimizer’s usefulness.

We applied a three-step protocol. *First*, we performed a feature-level gap analysis: every recommended feature was labelled *implemented*, *deferred*, *dropped*, or *superseded*. We then recalculated the cumulative reuse value and cohesion for the implemented subset to estimate optimization loss. *Second*, two researchers independently carried out open coding of the interview transcripts, followed by axial coding to surface cross-cutting themes; inter-coder reliability was substantial (Cohen’s $\kappa\kappa = 0.78$). *Third*, we triangulated these themes against the Jira rationales and effort logs to confirm or refine our interpretations.

**Table 1**
Summary of data sources, purposes, and analytical methods used in the study.

| Data Source | Purpose | Analysis |
| --- | --- | --- |
| App description (Stronger Together) | Feature identification (**RQ1**) | Text preprocessing and agglomerative clustering for feature extraction. |
| Peer apps descriptions (Google Play) | Feature extraction and evaluation (**RQ1–RQ2**) | NLP-based feature extraction and clustering; computation of reuse and cohesion metrics for bi-objective optimization of release planning. |
| Release artifacts | Implemented features (**RQ3**) | Identification of the gap between implemented and recommended. |
| App store metadata (Stronger Together) | External validation of implemented features (**RQ3**) | Cross-verification of extracted features against store metadata. |
| Developer interviews | Decision rationale (**RQ3**) | Thematic analysis to understand prioritization decisions. |

We report four indicators: (i) *adoption rate*, the percentage of high-priority recommendations actually implemented; (ii) *realised vs. potential reuse value*; and (iii) *realised vs. potential cohesion*.

## 2. Empirical Results

In this section, we answer the research questions sequentially, based on the results obtained from both automatic and manual analysis (Section 3) and the discussions held between the research and industry teams.

### 2.1. Feature Distinction and the Composition of the STRONGER TOGETHER (RQ1)

We mined 2,704 featurelets from the STRONGER TOGETHER’s app description. We used these featurelets and generated 991 search queries to search the Google Play Store. This yielded valid results for 22.7% of the queries, where each query retrieved at least one result. We identified 1,069 unique apps through this brute-force search. In the “Health & Fitness” category, 54.6% of the uniquely retrieved apps shared at least one feature with STRONGER TOGETHER, and over a quarter (29.7%) had two or three features in common. Figure 4 shows the distribution of these results.

Notably, two apps appeared in 22.9% of our search queries (also the highest number of hits), indicating a high similarity between STRONGER TOGETHER and these apps. We calculated each app’s similarity degree (number of shared functionalities) and difference degree (number of differing functionalities) compared to STRONGER TOGETHER. We then constructed a weighted network where each app is a node, and edges represent shared functionalities between an app and its peers. We consider these functionalities to be candidates for feature reuse. Edge colors indicate whether the similarity degree is high (green) or the difference degree is high (blue), with weights normalized for minor similarities. Figure 3 presents this network, with STRONGER TOGETHER as a red node. Apps with significant functionality overlap are highlighted in green and blue.

We refined our set of retrieved apps to 140 highly relevant ones, as many apps were not. For example, we found `om.bumble.app`, a dating app, during our search for peer-to-peer community support features similar to STRONGER TOGETHER. Although the brute-force search uncovered a broad range of products, we decided to narrow our focus through expert analysis and research and development efforts at Curatio. One of the analysis methods we used to remove irrelevant apps was by pruning nodes with a high degree of difference (blue nodes in Figure 3). Consequently, we selected 140 of the 1,069 apps retrieved and identified 134 relevant features from a total of 491 featurelets across these apps. Each feature, clustered through agglomerative greedy clustering (24), is represented as a group of featurelets.

To ensure transparency and reproducibility, we applied clear inclusion and exclusion criteria when selecting peer apps. From 1,069 apps retrieved from the Google Play Store using STRONGER TOGETHER featurelet queries, we included English-language apps focused on health, social support, or community functions with substantive descriptions, while excluding personal, dating, or irrelevant apps (e.g., `om.bumble.app`). Each app underwent preprocessing, feature extraction, clustering, and similarity analysis. Apps with low-quality descriptions or high differences were pruned through expert review, yielding a curated set of 140 highly relevant apps for comparative analysis.

> From 2,704 featurelets of STRONGER TOGETHER, we retrieved 1,069 unique apps via 991 search queries. After pruning irrelevant or low-quality apps, 140 highly relevant apps remained, from which 134 features were extracted and clustered. A weighted similarity network highlighted apps with overlapping functionalities, providing a dataset of meaningful peer apps for comparative analysis.

### 2.2. Value-Cohesive Next Release Plans for STRONGER TOGETHER (RQ2)

To calculate cohesion, we first identified each feature’s relevance by analyzing its occurrence frequency in the apps in the “Health & Fitness” category and across all retrieved apps. Each feature $ff(ee)$ (where $ee = 1, , 134$ ) was assigned a relevance score, $rrvvvvvvvvvveeccvv(ee)$, based on its status, vision, and scope for STRONGER TOGETHER, with scores ranging from one to nine (Figure 5-b). We then determined the frequency of each feature’s occurrence in apps (5-a) in the “Health & Fitness” category and all retrieved apps to calculate $eeiiaaccrriivveeccvv(ee)$ for each feature. The cohesion score, $cccchvveeeeccee(ee)$, was computed using the formula in Equation (4), and its distribution is displayed in Figure 5-c.

We used expert judgment to estimate the effort required for each feature development in the STRONGER TOGETHER

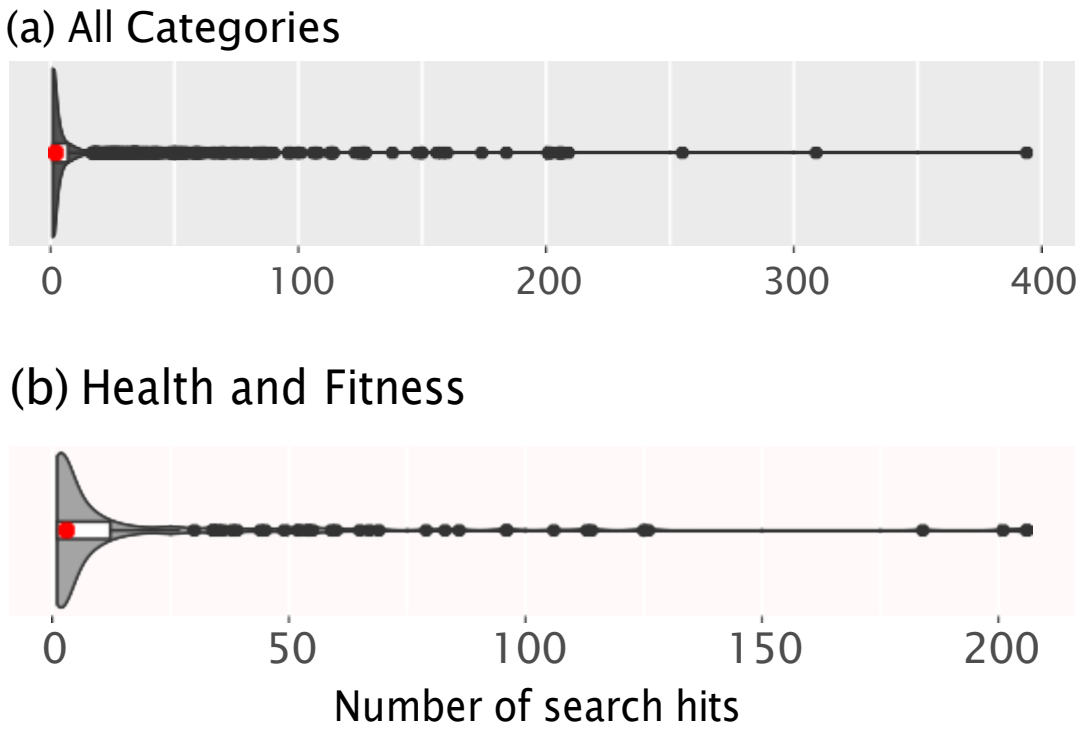

**Figure 4:** Number of features shared with Stronger Together for each peer app identified by our brute-force search: (a) across *all* Google Play categories and (b) restricted to the “Health & Fitness” category.

(Figure 5-d). Input from two domain experts was averaged to determine a person-hour estimate for each feature. Although this method may not account for all factors in effort estimation, it offers a useful starting point. For planning the next release, the team estimated that one-fourth of the total required effort was available. This estimate, while not guaranteed in Curatio, helps the production team gauge development and innovation potential. Based on this, we estimated $CCvvaavvcceeiiCC = 2,421$ person-hours for the production team’s available capacity.

We ran our solution approach and optimized the results, with each Pareto solution taking an average of 44 ms to compute. We identified five Pareto solutions, each balancing value and cohesion of features while considering implementation effort and available capacity. Figure 6 visualizes these solutions. Each Pareto solution represents a scenario where no other solution is better in one dimension (value or cohesion) without being worse in the other. Note that converting a bi-objective solution to a single objective and solving iteratively, as described in Equation (9), does not guarantee a complete set of non-dominated solutions (Pareto front). As a result of this step, we offered five optimized plans to the product team, each designed to balance value and cohesion within the allocated 2,421 person-hours, as shown in Figure 6. After discussing each plan and its components with the product team, they identified “Plan K” (annotated in Figure 6 as (*k*) with $vvvvvvvvvv = 315$ and $cccchvveeeeccee = 47$) as the best match. Consequently, the team proceeded with the implementation period without further involvement or intervention from the research team.

Feature relevance and cohesion were calculated for 134 extracted features using occurrence frequency and expert-assigned scores. Using a bi-objective optimization, five Pareto solutions were generated balancing value and cohesion, from which the product team selected “Plan K” as the optimal next release plan.

Following the generation of the Pareto-optimal release plans, the final selection was made through a structured discussion between the research team and Curatio’s product stakeholders. Rather than selecting a plan solely based on its numerical objective values, the team reviewed the candidate plans side by side, considering their practical implications for implementation. The discussion focused on feasibility given existing technical debt, regulatory readiness, development capacity, and alignment with the near-term product roadmap, as well as anticipated user impact. Although some alternative plans offered marginally higher reuse value or cohesion scores, Plan K (value = 315, cohesion = 47) was judged to provide the most balanced and actionable trade-off under the current organizational and technical constraints. This collaborative decision-making step ensured that the selected plan was not only optimized but also realistically deployable in the upcoming release.

## 2.3. Follow up Assessment of Implemented vs. Recommended Releases (RQ3)

Twelve months after we delivered the recommendations, Curatio had shipped two major updates, giving us a clear point for follow-up. We reviewed release notes, user feedback, and held debrief sessions with the product team.

### 2.3.1. Adoption Metrics and Feature Status

We classified each candidate feature into one of the following four categories:

△ **Recommended and implemented**: features present in both the optimized plan and the shipped releases.

○ **Recommended but not implemented**: features the optimizer selected that were ultimately postponed or dropped.

□ **Not recommended yet implemented**: features added by the team for strategic or tactical reasons.

— **Neither recommended nor implemented**: features outside the optimized plan that also did not appear in the released product.

Figure 7 visualizes these four status groups.

To understand these discrepancies, and given that the researchers were not involved in the decision-making and production process, we conducted in-depth interviews with the production experts to compare the proposed features with those implemented. Figure 7 illustrates the intersection and status of the features in our identified “Plan K” (annotated in Figure 6 with $vvvvvvvvvv = 315$ and $cccchvveeeeccee = 47$). Plan K included seven features chosen from 25 highly valuable features extracted from peer apps in the marketplace for reuse purposes. Among these, the production team implemented five and deprioritized two features related to integrating machine learning. The primary reason for this decision was the lack of readiness for machine learning integration at the time of production. Instead, the company implemented three other features, focusing on enhancing patient communication by enabling different types of multimedia and asynchronous messaging.

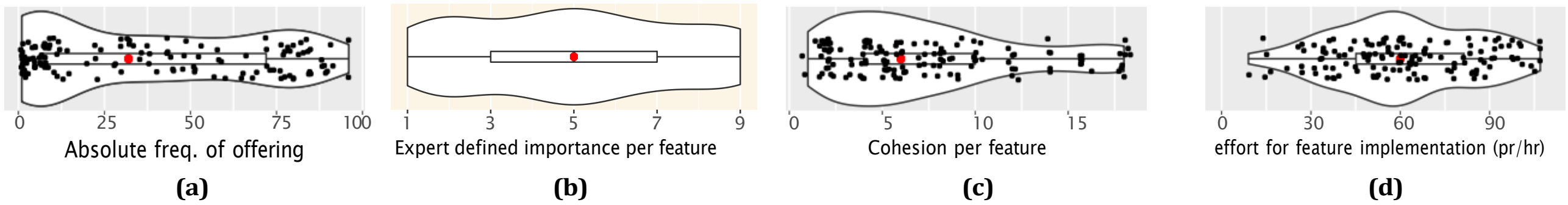

**Figure 5:** (a) Distribution of value among retrieved features, as defined in Equation (1), based on their frequency. (b) Distribution of feature relevance to Stronger Together on a Likert scale by experts, and (c) feature cohesion as the product of relevance and importance, (d) expert-defined Effort estimation based on person-hours.

It was found that certain over-optimized solutions were impractical in real-world applications due to technological constraints and the unpredictability of user needs. However, several of our recommendations were successfully integrated and highly valued by the team, particularly those that enhanced user experience and system cohesion. We analyzed the reasons for these discrepancies and identified four key factors, which we refer to as *planning Traps*, and will reflect on them in the discussion section.

> Twelve months later, Curatio shipped two updates. Of the seven features in “Plan K”, five were implemented, and two were postponed due to technical constraints, while three additional features were added. Several recommendations were successfully integrated, highlighting value and revealing practical limitations.

## 2.4. Qualitative Insight. Why Our Optimized Solutions Were Not Implemented in Practice?

To contextualize the numerical gap analysis, we carried out six semi-structured interviews. The interview guide comprised three sections: (i) a feature-by-feature review of the optimizer’s shortlist, (ii) a discussion of decision factors such as technical feasibility, user feedback, market context, and regulatory constraints, and (iii) reflections on how the optimizer’s output influenced sprint planning. As a result of this analysis, we identified some generalized reasons why the optimized plan we developed was not fully implemented. We formalized these lessons learned in the four traps that optimized release plans might face:

***Trap 1: Local Maxima:*** When designing super apps or adding features, optimizing the feature set is critical. While our proposed changes for the next release may enhance app quality, they might not yield the best overall value. Focusing exclusively on incremental improvements can lead to local maxima, where short-term gains overshadow long-term potential. This is a common consequence of short-term release cycles designed to deliver updates to end-users more quickly. To counter this, continuous evaluation and impact assessment are essential. Balancing feature releases with a strategic focus on achieving global maxima ensures sustainable growth and innovation. Incorporating user feedback and preferences plays a key role in enhancing overall value. An iterative development approach helps the product remain competitive and responsive to evolving user needs, avoiding the pitfalls of short-sighted recommendations and suboptimal outcomes. This phenomenon is illustrated in Figure 8 (Trap 1). The horizontal axis shows the product space, while the vertical axis shows the value we are trying to maximize. Assuming that the app we are planning for its next release is the red rectangle, if we provide short-sighted recommendations, we may climb the hill to the left and end up in the local maxima. In this case, we missed finding the best feasible solution globally (hill on the right).

***Trap 2: Emerging Maxima*** Short-term feature increments may misjudge market acceptance. What initially appears insignificant can gain traction and attract users over time (Figure 8, Trap 2). For instance, a change predicted to lower app value (Figure 8, Trap 2-a, b) might ultimately increase it as users begin to appreciate its benefits (Figure 8, Trap 2-c), resulting in a new maximum value. This highlights the importance of considering both immediate and long-term effects on user satisfaction and app value. Even features that seem low-value at first can significantly enhance perceived value as users adopt and engage with them, particularly when introducing innovative functionalities.

***Trap 3: Fading Maxima*** Short-term optimization can lead to flashy features that lose appeal over time. While a new feature might initially attract attention (Figure 8, Trap 3-a, b), it may not sustain customer engagement or could even harm app value (Figure 8, Trap 3-c). Thus, continuous evaluation is crucial to ensure features maintain or enhance their value over time.

***Trap 4: Hills’ growth*** Copying a dominant competitor (i.e., the app closest to the Pareto) (Figure 8, Trap 4 - a’) may position our app (Figure 8, Trap 4-a) in a crowded market (Figure 8, Trap 4-b), making it too similar to well-known alternatives and potentially causing customer loss to the competitors (Figure 8, Trap 4-b’). In platform-mediated ecosystems and open marketplaces, such optimization risks impractical solutions. Nonetheless, Curatio views these plans (specifically “Plan *k*”) as a starting point for the enhancement of STRONGER TOGETHER and will monitor the market to avoid these pitfalls.

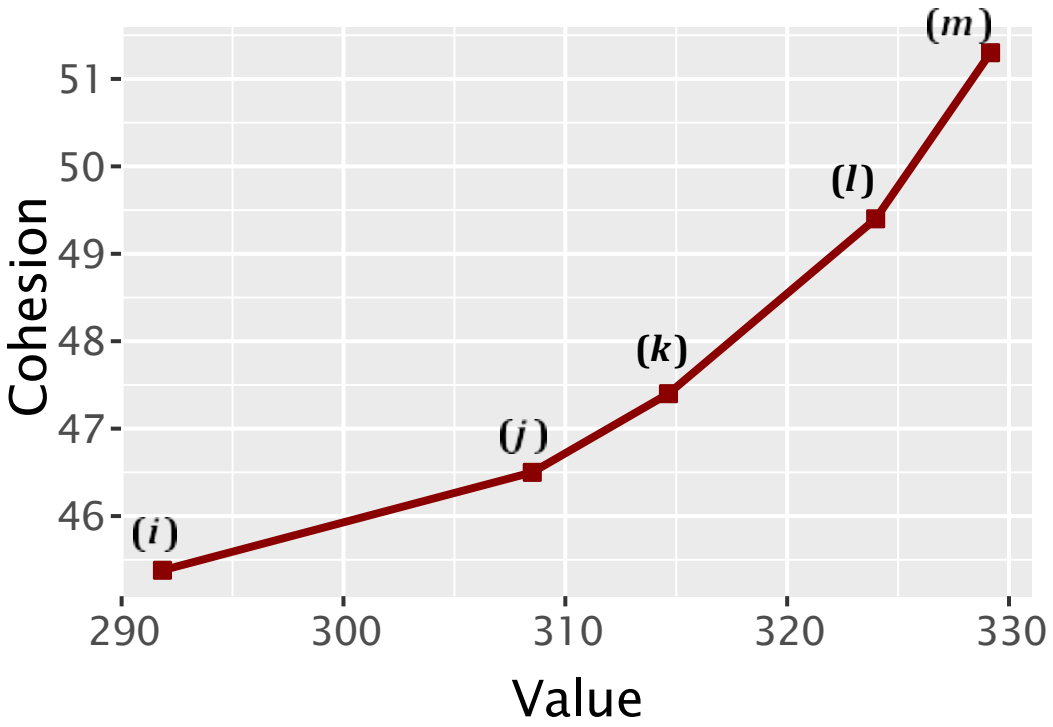

**Figure 6:** Pareto optimal solutions as the result of bi-objective optimization with the constraint of Capacity = 2,421 Pr/hr. We identified five optimal release plans, and “Plan *k*” was selected as the best match for the product team.

## 3. Limitations and Threats to Validity

In the following, we discuss potential threats to the validity of our study and outline the mitigation strategies adopted, following established guidelines for empirical software engineering research.

**Internal Validity:** A key internal validity threat concerns our utilization of *feature reuse value*, which we define based on the frequency of feature appearance across peer applications. While this proxy has been used in prior work, it may underrepresent disruptive or innovative features that appear less frequently but could yield high strategic value (e.g., advanced machine learning–based functionality). Our objective was not to identify novel features, but to support Curatio in identifying widely expected baseline functionality. Innovation-oriented decisions were therefore intentionally left to stakeholder judgment and interpreted alongside optimization results. Another internal threat relates to feature interaction effects. While we assessed the relevance of new features with respect to existing ones to preserve conceptual coherence in STRONGER TOGETHER, we did not explicitly model positive or negative synergies among newly introduced features. To mitigate this threat, the feature combinations were reviewed and validated iteratively with Curatio stakeholders across releases, and future work may incorporate more expressive cohesion or dependency models. Given the longitudinal nature of the study, organizational changes and evolving requirements could have influenced outcomes independently of the proposed optimization. For this reason, any changes in priorities and constraints were explicitly documented and discussed during repeated planning cycles with the same stakeholder group, allowing interpretations to be grounded in the organizational context. Finally, researcher bias may affect the interpretation of qualitative findings (e.g., identification of release or innovation traps). To mitigate this, we ensured that the qualitative insights were derived through triangulation of multiple data sources, including interviews, quantitative optimization outputs, release documentation, and joint researcher–practitioner discussions, reducing reliance on a single analyst or perspective.

**External Validity:** This study is based on a single, longitudinal industry case conducted in close collaboration with Curatio. As with other industrial case studies, our goal is not to claim statistical generalizability, but to provide analytically grounded insights that should be interpreted in light of the study context and constraints. The release planning challenges observed here reflect Curatio’s regulatory environment, product strategy, and organizational practices, and may not directly transfer to all digital health or mobile application settings. The transferability is supported through rich contextual description, use of established release planning formulations, and explicit differentiation between case-specific observations and generally applicable methodological elements. Reliance on expert judgment for effort estimation and feature relevance may further limit generalizability. While absolute values may be context-dependent, the underlying methodology is configurable and can be adapted to organizations with different constraints, expertise, or market conditions. Scalability also poses a threat, encompassing not only computational effort but also the retrieval and validation of comparable features across large app ecosystems. We explicitly discuss scalability limitations and note that both insufficient and excessive numbers of comparable apps may affect reliability, positioning this as a boundary condition of applicability rather than a methodological flaw. Finally, the study spans 12 months and may not capture long-term impacts. The longitudinal design allowed observation across multiple releases, but we refrain from making claims about unforeseen long-term effects.

**Construct Validity:** A threat to construct validity arises from the extraction of features using featurelet (bi-gram and tri-gram) clustering from app descriptions. Although this approach is well established (24), it may omit implicit or undocumented functionality, leading to incomplete feature representations. To mitigate this issue, the feature definitions were reviewed with domain experts, and missing or ambiguous features were clarified during stakeholder discussions. Additional construct validity threats stem from subjectivity in stakeholder-provided inputs, such as feature relevance, effort estimates, and prioritization. We ensured that the ratings were elicited using established ordinal scales (1-9) consistent with release planning practice and were incorporated using weighted modelling aligned with Ruhe’s release planning framework (31). This approach emphasizes organizational intent rather than individual preferences. Moreover, constructs such as *reuse potential* and *product cohesion* may be interpreted ambiguously. To mitigate this, all constructs were explicitly defined, grounded in prior literature, and operationalized consistently across analyses. Additional explanations and examples were included to improve interpretability.

**Conclusion Validity:** A potential conclusion validity threat is the misinterpretation of optimization outcomes as guarantees of product or business success. This study does not claim causal links between optimized plans and downstream business or user outcomes. Conclusions are restricted to the quality of decision support and trade-off exploration within the release planning context. Metrics such as reuse value and cohesion are treated as analytical proxies, not predictors of success. Another threat involves overstating the significance of Pareto-optimal solutions. Here, the optimization results are presented as candidate release plans and were interpreted jointly with industry stakeholders. Final conclusions are grounded in a combination of quantitative analysis and qualitative validation through interviews and practitioner feedback. Our concept of innovation traps was developed based on discussions with the production team. While alternative interpretations may exist, these insights are framed as empirically grounded observations rather than exhaustive categorizations, and are explicitly bounded by the study context.

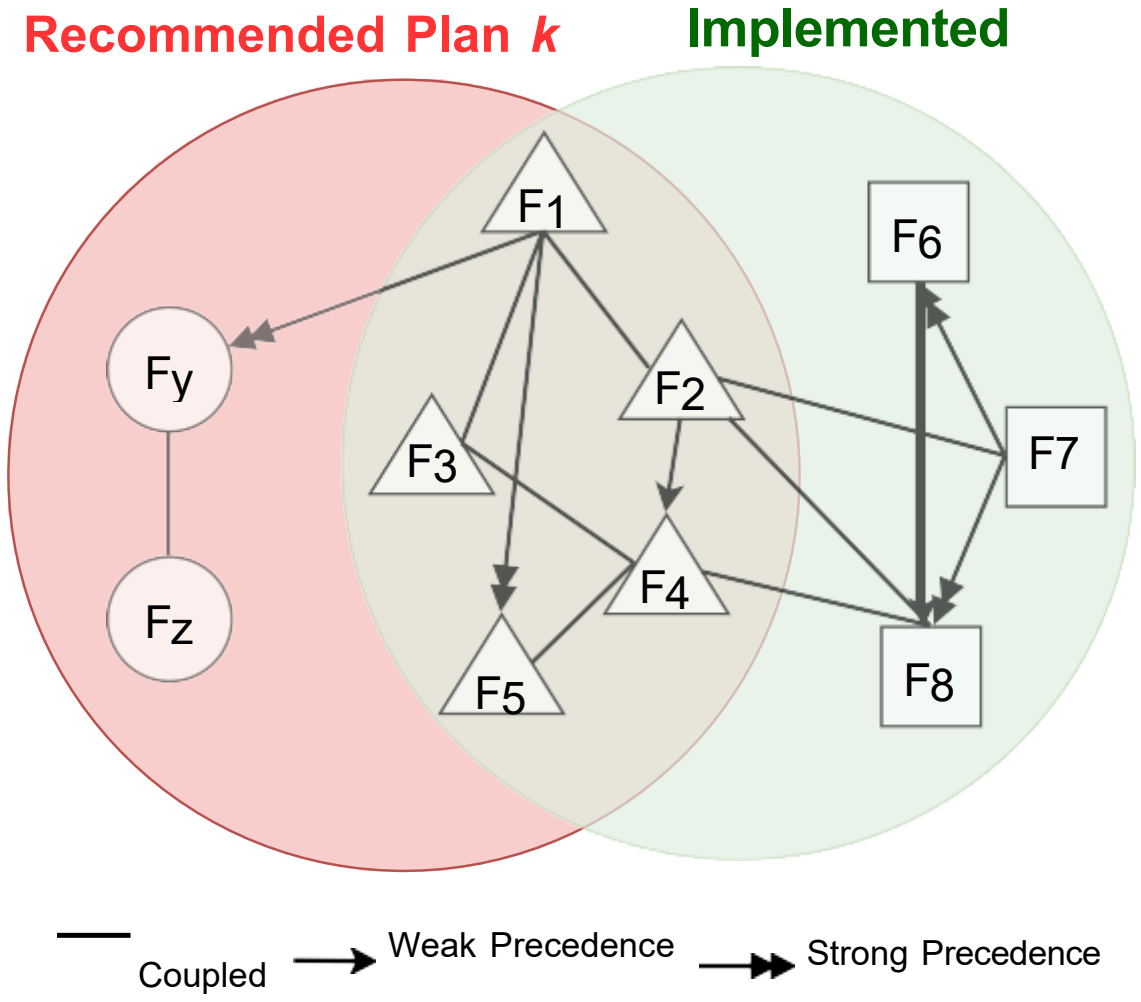

**Figure 7:** Comparison of features implemented by the Curatio for Stronger Together and our optimized Next Release Plan. The company implemented five out of seven recommended features ($FF_1 - FF_5$) in “Plan *k*” with additional three feature ($FF_6 - FF_8$).

## 4. Related Work

We reflect on the mobile app release planning literature and provide an overview of open innovation in the software engineering field.

### 4.1. Release Planning and the Next Release Problem for Apps

Mobile apps have been extensively discussed in the software engineering community, especially within the requirements engineering discipline (17; 35; 36). Additionally, the perspective of crowdsourcing requirements has also been explored (37). Prioritization and planning of apps have been explored by several authors (38; 21; 39). Iqbal et al. (40) proposed using crowd-generated data to identify key features for apps, using machine learning for automated requirements extraction. Mougouei and Powers (41) suggested using user preferences and integer programming to determine the optimal feature set within resource constraints. Shen et al. (42) developed a Multinomial Naive Bayes model to consider the app’s current condition and update goals. Nayebi et al. (43) conducted a survey study to understand developers’ release strategies by surveying 36 app developers. They concluded that half of the developers have a clear release plan and believe that their plan affects user feedback. In another study, Nayebi et al. (9) studied releases of 917 open-source mobile applications and found that 44.3% of releases were never introduced to the market. They introduced "Marketability" as a new release decision problem and conducted a survey study to understand its importance to developers. Furthermore, they demonstrated that predictive analytics can be utilized to inform marketability decisions. To help developers discover the characteristics of a successful release with high impact, Martin et al. (44) performed a time-series analysis of the release of the most popular application on Google Play over a 12-month period. They analyzed the properties that can increase the value and result in a high-impact release. They reported that mentions of new features increase the impactfulness of the release and result in higher ratings for the application.

### 4.2. Product Innovation in Software Engineering

Crowdsourcing is a key component of open innovation, a strategy that uses external knowledge to gain a competitive edge. Web-based forums are commonly used to gather requirements from stakeholders in both open source and enterprise projects (45). Munir et al. (46) offer a comprehensive review of open innovation in software engineering. Wnuk and Runeson (47) proposed a framework to advance open innovation in software engineering, addressing the lack of methods, tools, and frameworks and highlighting the challenges of transitioning to an open innovation model. Nayebi and Ruhe (48; 49) and Conboy and Morgan (50) specifically explored the integration of open innovation processes into software release decisions. However, open innovation processes come with challenges. West and Gallagher identified three challenges to open innovation: maximizing the use of internal innovation, incorporating external innovation, and motivating the supply of external innovations. Additionally, they analyzed and classified the strategies used in practice to overcome these challenges. Munir et al. (51) further explored what software engineering processes have been used for open innovation by performing an exploratory embedded case study for Sony Mobile. They reported that the adoption of open innovation at Sony Mobile resulted in benefits such as obtaining free features, free maintenance, and increased quality assurance from the community, giving Sony Mobile a competitive edge. Nayebi et al. (6) further discuss the benefits of open innovation for eliciting data regarding product features, value, and trends. They describe an Open Innovation system designed to meet data needs through crowdsourcing and text mining platforms, facilitating the automatic understanding of user responses. The authors explore utilizing Analytical Open Innovation (AOI) to solve release planning problems and define seven different aspects and problems that must be considered in release planning.

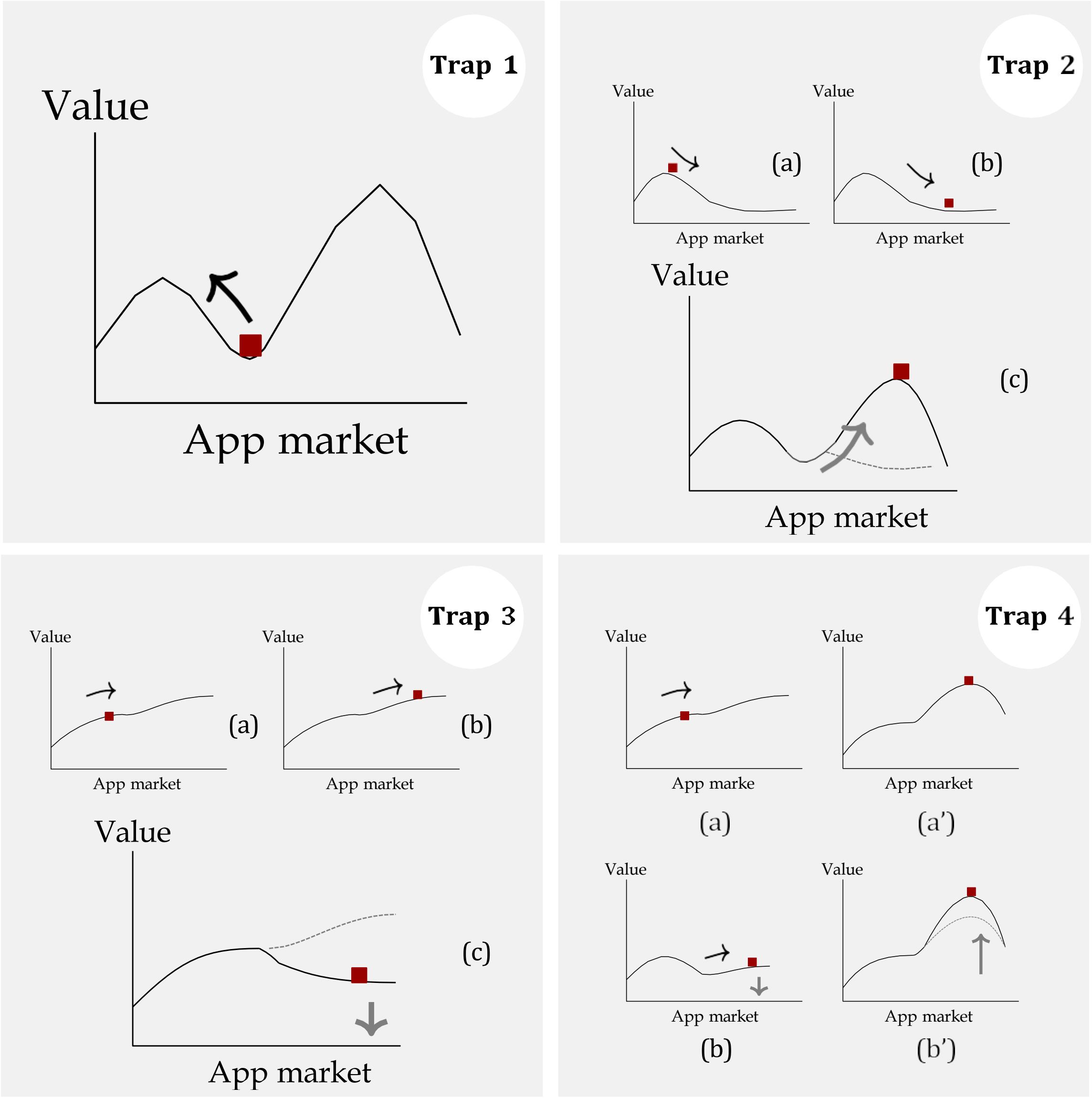

**Figure 8:** (1) Trap 1 - The suggested increment leads to climbing a hill and reaching a local maxima. (2) Trap 2 - While we evaluate the change as negative (a), by providing the feature to the market (b), we get the customers attracted and reach a new maxima (c). (3) Trap 3 - suggesting a trendy feature in the next increment; however, the maxima is fading as we reach there. (4) Trap 4 - We suggest a trendy feature in the next increment (our app (a) and competitor app (b)); however, the maxima is fading as we reach there (our app (c) and competitor app (d).

They discuss the individual value of features and the value of synergies among features by introducing a value map. Moreover, they discuss the necessity of reliable estimates for resource consumption, emphasizing the importance of up-to-date information on factors influencing effort estimates, such as product size and complexity.

## 5. Discussion and Future Work

We situate our contribution within this wider research context, drawing on its methodological perspectives, empirical investigations, and supporting research artifacts (52; 53; 54; 55; 56; 57; 58; 59; 60; 61; 62; 63; 64; 65; 66; 67; 68; 69; 70; 71; 72; 73; 74; 75; 76; 77; 78; 79; 80; 81; 82; 83; 84; 85; 86; 87; 88; 89; 90; 91; 92; 93; 94; 95; 96; 97; 98; 99; 100; 101; 102; 103; 104; 105; 106; 107; 108; 109; 110; 111; 112; 113; 114; 115; 116; 117; 118; 119; 120; 121; 122; 123; 52).

This twelve-month study used marketplace data and bi-objective optimization to show how targeted reuse can help a firm protect its legacy code base while still delivering innovative features. By treating the app store as an open laboratory, we obtained a fair and current picture of the *product space* and a workable proxy for feature *value*. These two ideas anchor the discussion.

*Product space.* Whether a team is planning a new product or extending an existing one, it first needs a clear map of the surrounding ecosystem. Our RQ1 results demonstrated that app store mining can locate an app within that ecosystem and expose both baseline expectations and unserved niches. Curatio used this map to judge which peer functions to adopt and which gaps to exploit.

*Value.* Feature valuation is inherently fluid because user behaviour, system state, and external forces all shift over time. To keep the analysis practical, we used feature frequency across peer apps as a stand-in for value. Although coarse, this metric matched Curatio’s own sense of what users deem essential and gave a transparent way to measure the payoff of reuse.

Optimization remains a powerful tool for gaining a competitive edge, yet its prescriptions can be brittle in domains such as digital health where regulation, technology, and user expectations move faster than development cycles. Carlshamre’s notion of the “good-enough” release still applies: there is no fixed rule that tells a team when to stop optimizing (124). Curatio raised legitimate doubts about the long-term viability of several highly ranked features. Our follow-up confirmed that practical constraints related to feasibility, cost, and market timing can block theoretically perfect plans. In such cases, a balanced, good-enough roadmap, revised often, outperforms a one-off optimization that assumes a static world.

Several extensions are planned. First, we aim to integrate architectural compatibility into the cohesion metric so that reuse decisions reflect technical as well as functional fit. Second, we will prototype a lightweight, continuous re-planning module that recalculates value and cohesion after each sprint, helping teams respond to market shifts in near real time. Finally, we intend to replicate the study across multiple organizations to test whether the same release traps appear under different regulatory regimes and product domains. Additionally, while our current study focuses on feature selection and release planning methodology, exploring how adoption rates, reuse value, and cohesion scores translate into product success, user satisfaction, or business outcomes would be a valuable extension for future research. Collectively, these steps should deepen our understanding of when and how “good-enough” solutions outperform more elaborate alternatives in fast-moving software markets.

## 6. Conclusion

Working with Curatio, we first mapped the competitive landscape for STRONGER TOGETHER and identified 134 reusable, user-visible features across 140 relevant peer applications (RQ1). This analysis showed that the ecosystem consists of both widely adopted commodity functionality and a smaller set of more distinctive features, providing a concrete basis for distinguishing where reuse is appropriate and where innovation carries strategic value. We then produced a bi-objective release plan that explicitly balanced reuse value with product fit and cohesion (RQ2). After one year, we compared this plan with the two market releases Curatio actually delivered, enabling an assessment of how optimized recommendations translate into practice (RQ3).

The outcomes were telling. Five of the seven high-priority recommendations shipped, giving the product roughly eighty percent of the reuse value predicted by the optimizer, while two machine learning items were deferred due to technical constraints. The qualitative analysis revealed that release planning remains a complex, context-dependent problem: solutions that appear optimal in planning can become impractical when real-world organizational, technical, and regulatory constraints surface. Through this analysis, we identified several potential pitfalls, or “release traps”, that can hinder progress. For example, overloading an app with too many reused features can overwhelm users, while blindly mimicking popular features from competitors without alignment to product goals and user needs may dilute the app’s value proposition. Similarly, excessive reliance on reuse without adaptation can limit opportunities for meaningful differentiation.

Three practical insights follow from this study. First, reuse is indispensable in digital health for reducing risk and accelerating delivery, but it must be applied selectively to preserve product identity. Second, an achievable “good enough” roadmap can deliver more value in practice than a technically optimal but unattainable plan. Third, frequent re-planning is essential, as market conditions, regulatory requirements, and internal constraints can shift significantly within a single release cycle.

Overall, this work shows that reuse-oriented, data-driven optimization can meaningfully support release planning decisions in practice, while also highlighting the limits of purely technical solutions in complex, real-world product environments.